# Rapid evaluation of net in-coupling efficiency in waveguide input gratings: a chain-based power transfer model and zone-by-zone optimization under fabrication constraints

Zihan Zhou, Xiang Zhang, Weidong Chen, Chang Chen, and Sensong An

**Abstract**

Low in-coupling efficiency is a major limitation of augmented-reality waveguides. We propose a novel computational model that tracks how the guided power is split at each grating interaction from the local diffraction response of the grating. It gives accurate in-coupling efficiencies quickly without system-level ray tracing, enabling fast design and optimization of zoned slanted surface-relief gratings. Compared with system-level ray tracing, its full-field harmonic-mean efficiency deviates by less than 1%, and optimization is more than three orders of magnitude faster. The method applies directly to different waveguide platforms, grating sizes and exit pupil distances, and grating fabrication processes.

## 1. Introduction

Augmented-reality (AR) glasses have advanced rapidly, but insufficient brightness remains one of their main limitations: maintaining adequate ambient contrast under strong outdoor light requires a bright light engine and a low-loss combiner [1,2]. A major cause of the low optical efficiency of diffractive waveguides is light leakage at the input grating (IG) [2]. The input grating couples collimated image light from the projector into guided channels that satisfy the total internal reflection (TIR) condition. When the coupled light returns to the grating after TIR, the same grating diffracts it again, into the backward guided channel or out of the waveguide. By reciprocity, the fraction of guided power lost at each return is no smaller than the initial in-coupling efficiency, and asymmetric structures such as slanted gratings cannot avoid this loss [3–7]. Reported in-coupling efficiencies of input gratings are mostly 25%–35% [4,8,9], and the loss at the edge of the field of view can exceed 70% [2]. The net in-coupling efficiency is therefore determined jointly by the initial coupling and the power retained over subsequent interactions. A thinner substrate shortens the spacing between successive interactions, so the guided light returns to the input grating more often [3,4]. Goodsell et al. derived a geometry-based in-coupling efficiency limit and presented a metagrating design that approaches it [3], and Nelson et al. analyzed repeated interactions in thin waveguides and the effects of thickness and zeroth-order reflection on power retention [4]. Reciprocity of waveguide-mode scattering matrices constrains the coupling between channels [10]; on this basis, Zhao et al. established an efficiency analysis framework for uniform and spatially varying input gratings, with numerical results mainly for uniform gratings [11].

Dividing the input grating into zones with different local responses can further improve efficiency and image quality. Goodsell et al. jointly optimized the efficiency and image quality of multi-zone input couplers [12], Ni et al. combined rigorous coupled-wave analysis (RCWA) with ray tracing to study the effect of zoned gratings on illuminance uniformity [13], Xiong et al. experimentally validated a three-zone metasurface input coupler [8], and Fan et al. divided the grating into three zones by the number of interactions and removed the grating downstream [9]. Region-selective interlayers can tailor the angular response [14], and structural design and regional geometry optimization can change the loss or the number of repeated interactions [15,16]. Polarization conversion can suppress re-out-coupling [7,17–20], and metal layers can improve in-coupling for the polarization with lower in-coupling efficiency [21]. For propagation calculations, Zhang et al. stored beam-propagation information so that the results of repeated grating interactions could be reused during optimization [22]. Evaluating a zoned design is harder than evaluating a uniform grating. Each zone has a single profile that must serve all field angles, and its response also changes the guided power reaching the downstream zones; changing the exit pupil distance or the grating radius changes the illuminated region and the interaction positions of each field. Every value of the geometric parameters therefore requires a new zone-by-zone search, and each search requires many efficiency evaluations, which is too costly with system-level ray tracing. Existing theoretical analyses mainly address uniform gratings, and numerical optimization is mostly performed at single design points.

We propose a method for fast evaluation of the in-coupling efficiency of input gratings and, building on it, zone-by-zone optimization under fabrication constraints. At the core of the method is a chain-based power transfer model. The local response of the grating is precomputed by RCWA and stored in a response table; the power split at each interaction is then recorded step by step along the propagation path of the guided light in the grating, with the forward and backward guided light solved together (Section 3). We divide the design space of the input grating into three classes of parameters: platform parameters set by the overall system (substrate thickness, field of view, and exit pupil), optimization variables (exit pupil distance, grating radius, and the profile of each zone), and grating parameters set by the fabrication process (slant-angle range and aspect-ratio limit) (Section 2). For any combination of the three classes, the chain model quickly gives the in-coupling efficiency; on this basis, the optimization variables that maximize the in-coupling efficiency can be found for given platform and grating parameters. We take three platforms as examples: a baseline platform P1, a platform P2 with only the substrate thickness changed, and a platform P3 with only the fabrication constraints relaxed (Section 4). On each platform, we compare the results with those of an optimization in which the objective is evaluated directly by system-level ray tracing (Section 5). The efficiency predictions of the two differ by less than 1% in relative terms, the highest optimized efficiencies differ by at most 0.006, the best designs from the two workflows show similar zone trends on P1 and P3, and optimization with the chain model is more than three orders of magnitude faster. The method is general and applies to any grating fabrication process, grating geometry, and platform parameters. This work is limited to a single wavelength and to one-dimensional gratings with weak polarization conversion.

## 2. System Geometry and Performance Metrics

Fig. 1 shows the geometry. The origin is the normal projection of the exit pupil center onto the grating plane. The grating vector lies along $x$, the grooves run along $y$, and $z$ points into the substrate. The projector exit pupil is a uniformly illuminated circular area of diameter $D = 3\,\mathrm{mm}$, parallel to and separated from the grating plane by a distance $h$. Let $\theta_x$ and $\theta_y$ be the signed angles from the $+z$ direction to the projections of the incident direction onto the $xz$ and $yz$ planes, respectively. The angles are positive when the projections tilt toward $+x$ and $+y$, respectively. The incident direction is then proportional to $(\tan\theta_x, \tan\theta_y, 1)$. The illuminated region on the grating plane is the exit pupil translated by $h(\tan\theta_x, \tan\theta_y)$. The circular input grating is centered at the origin and has radius $R$. For the $40° \times 30°$ field of view in Table 1, the minimum radius that covers all illuminated regions is

$$R_{\mathrm{c}}(h) = h\sqrt{\tan^2 20° + \tan^2 15°} + \frac{D}{2} \approx 0.452h + 1.5\,\mathrm{mm}. \tag{1}$$

When $R < R_{\mathrm{c}}$, the illuminated regions at the four field corners are clipped first. The ratio $R/R_{\mathrm{c}}$ specifies the relative radius.

Let $\lambda$ be the vacuum wavelength and $\Lambda$ the grating period. The in-plane components of the incident wavevector, normalized by the vacuum wavenumber $2\pi/\lambda$, are $k_x$ and $k_y$. Tangential wavevector match-ing at the grating [11] gives the normalized in-plane wavevectors of the forward and backward guided waves as

$$\boldsymbol{k}_{\parallel,\mathrm{F}} = \left(k_x + \frac{\lambda}{\Lambda}, k_y\right), \qquad \boldsymbol{k}_{\parallel,\mathrm{B}} = \left(k_x - \frac{\lambda}{\Lambda}, k_y\right). \tag{2}$$

The normalized in-plane and normal components, $\boldsymbol{k}_{\parallel}$ and $k_z$, give the displacement between successive encounters with the grating plane as

$$\boldsymbol{d} = \frac{2t}{|k_z|} \boldsymbol{k}_{\parallel}, \tag{3}$$

where $t$ is the substrate thickness, $n$ is the substrate refractive index, and the magnitude of the normalized normal wavevector component is $|k_z| = \sqrt{n^2 - \|\boldsymbol{k}_{\parallel}\|^2}$. The forward and backward guided wavevectors have the same $y$ component and different $x$ components. Their $|k_z|$ values can differ, so their round-trip displacements generally have different $y$ components. The forward and backward round-trip displacements are denoted by $\boldsymbol{d}_{\mathrm{F}}$ and $\boldsymbol{d}_{\mathrm{B}}$, respectively. Successive encounters with the grating form a propagation sequence. At points inside the grating but outside the illuminated region for a given field angle, existing guided light can interact with the grating again without additional in-coupling from outside. We refer to these portions as loss-only segments.

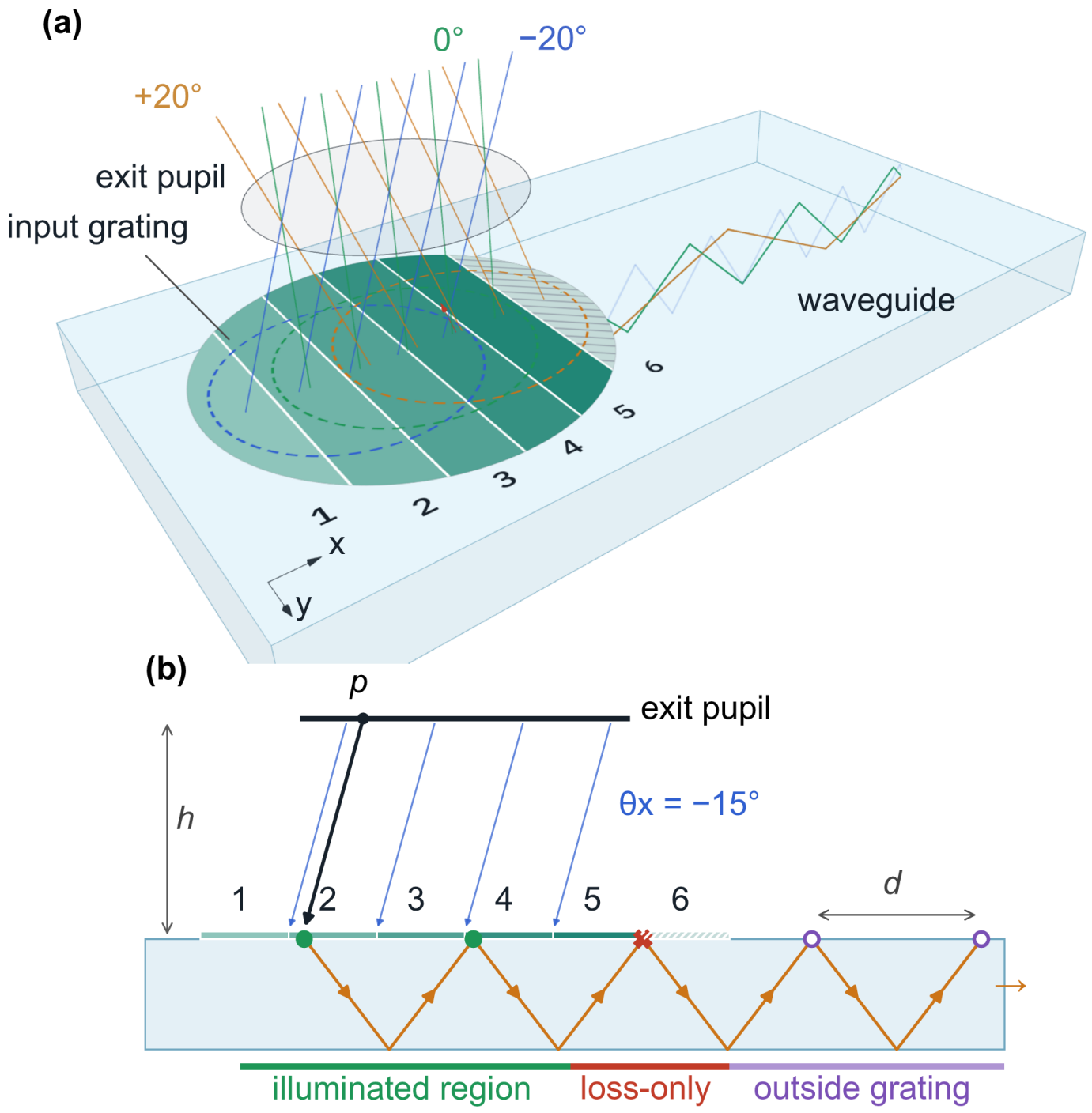

**Fig. 1.** Input grating geometry and propagation sequence. (a) Three-dimensional schematic. An exit pupil with a diameter of 3 mm is located a distance $h$ above the circular grating, which is divided into 6 equal-width zones along $x$. The three collimated beams correspond to $\theta_x = -20°, 0°, +20°$ at $\theta_y = 0$. The dashed circles show their illuminated regions. (b) Propagation sequence in the $y = 0$ cross-section. In-coupling of external light and repeated interactions of existing guided light both occur in the illuminated region. In the loss-only segments, existing guided light can lose power without additional in-coupling from that field angle. Outside the grating, the light propagates by lossless TIR.

Table 1 separates three parameter classes according to their role in the design. The overall system fixes the platform parameters, including the substrate index and thickness, wavelength, pupil diameter, and field of view. The optimization variables are the exit pupil distance $h$, grating radius $R$, and zone profiles.

We sweep $h$ and $R$ and optimize the profiles independently at each geometry. The grating has six equal-width zones along the propagation direction $x$, and a zone can remain unetched. The period, ridge material index, and allowed duty cycles, slants, and aspect ratios define the candidate profiles. A precomputed electromagnetic response table is shared across the geometry sweep for a given set of fabrication constraints.

**Table 1.** Parameter categories and settings for the three platforms.

| Category | Parameter | P1 (baseline) | P2 (thinner substrate) | P3 (relaxed fabrication constraints) |
| --- | --- | --- | --- | --- |
| Platform parameters | Substrate index $n$ | 2.0 | 2.0 | 2.0 |
| | Substrate thickness $t$ | 1 mm | 0.5 mm | 1 mm |
| | Vacuum wavelength $\lambda$ | 532 nm | 532 nm | 532 nm |
| | Exit pupil diameter $D$ | 3 mm | 3 mm | 3 mm |
| | FOV (horizontal × vertical) | $40° \times 30°$ | $40° \times 30°$ | $40° \times 30°$ |
| Optimization variables | Exit pupil distance $h$ | 0–8 mm | 0–8 mm | 0–8 mm |
| | Relative radius $R/R_{\mathrm{c}}$ | 0.6–1.4 | 0.6–1.4 | 0.6–1.4 |
| | Zone profiles | Optimized by zone; zones may remain unetched | | |
| Grating parameters | Period $\Lambda$ | 360 nm | 360 nm | 360 nm |
| | Grating material index | 2.0 | 2.0 | 2.0 |
| | Duty cycle range | 0.15–0.85 | 0.15–0.85 | 0.15–0.85 |
| | Slant-angle range | $-45°$ to $+45°$ | $-45°$ to $+45°$ | $-60°$ to $+60°$ |
| | Maximum aspect ratio | 2 | 2 | 3 |

The three platforms isolate the effects of substrate thickness and fabrication constraints. P1 is the baseline. In P2, the substrate thickness alone is reduced from 1 mm to 0.5 mm. P3 retains the thickness of P1 and raises the maximum absolute slant angle from $45°$ to $60°$ and the maximum aspect ratio from 2 to 3. The aspect ratio is the etch depth divided by the smaller of the horizontal ridge and groove widths. Together with the duty cycle, it sets the maximum permissible etch depth.

The primary metric is the harmonic mean of the net in-coupling efficiency over the full field of view, denoted by $\mathrm{HM}$ and defined as

$$\mathrm{HM} = \frac{\sum_{\boldsymbol{\theta}} w_{\boldsymbol{\theta}}}{\sum_{\boldsymbol{\theta}} \frac{w_{\boldsymbol{\theta}}}{\eta(\boldsymbol{\theta})}}. \tag{4}$$

Here $\boldsymbol{\theta} = (\theta_x, \theta_y)$ is the field-angle pair, $\eta(\boldsymbol{\theta})$ is the corresponding net in-coupling efficiency, and $w_{\boldsymbol{\theta}}$ is the field weight. If the net in-coupling efficiency is zero at any field angle with positive weight, we set $\mathrm{HM} = 0$ by continuity. Net in-coupling efficiency is the ratio of the power leaving the input grating region in the target forward guided channel to the external incident power. The denominator includes all incident power across the exit pupil, including the portion that misses the grating. With a field-angle spacing of $2.5°$, symmetry about $\theta_y = 0$ allows us to calculate only the field angles with $\theta_y \geq 0$ and assign a weight of 2 to the angles with $\theta_y > 0$. $\mathrm{HM}$ is more sensitive to low-efficiency field angles and is suitable for assessing full-field performance after brightness compensation. Zhao et al. also used this metric [11]. We also report the minimum field efficiency, $\mathrm{MFE}$, defined as

$$\mathrm{MFE} = \min_{\boldsymbol{\theta}} \eta(\boldsymbol{\theta}), \tag{5}$$

which measures performance at the least efficient field angle. Optimizing $\mathrm{HM}$ alone does not guarantee an increase in $\mathrm{MFE}$, so we use $\mathrm{MFE}$ to select among designs with similar $\mathrm{HM}$ (Section 3.3).

## 3. Chain Model and Zone-by-Zone Optimization

We build a chain-based power transfer model from the local diffraction responses and use it to optimize the grating zone by zone under fabrication constraints.

### 3.1. Three Propagation Models and Power Partitioning

External light enters the forward and backward guided channels through the $+1$ and $-1$ transmitted orders, respectively. After total internal reflection at the rear surface, the guided waves return to the grating plane. At each return to an etched zone, diffraction redistributes the guided power. Net in-coupling efficiency therefore depends on the first encounter and on every subsequent encounter before the guided light leaves the grating region. The three models in Fig. 2 describe this process.

When a forward guided wave returns to the grating, zeroth-order reflection keeps it in the same channel. The $-1$ transmitted order couples light into air, the $-1$ reflected order produces light that can escape through the rear surface, and the $-2$ reflected order converts light into the backward channel. The order signs are reversed for backward guided incidence. We use isotropic materials and unpolarized input. At each field angle, two mutually incoherent orthogonal linear polarizations carry equal incident power. We propagate the two inputs separately and average their output efficiencies. Let $\alpha$ be the fraction of local external incident power initially coupled into the forward channel and $\beta$ the fraction of incident forward guided power that does not continue in the same channel and polarization after one encounter. Guided reflections at the rear surface and outside the grating region are treated as lossless total internal reflection.

The full model tracks both guided channels. Backward guided light can enter directly from the external beam or through conversion from the forward channel. In either case, it can convert back and reach the forward output. This is why the model continues to track the co-polarized backward component included in $\beta$. Return can be appreciable in binary gratings with vertical ridges, where the two first-order in-coupling efficiencies are often similar, and in weakly slanted or shallow-etched profiles. In these cases the two channels must be calculated together.

When the contribution of backward-to-forward conversion to the forward output is negligible, the one-way model follows the forward sequence alone and retains a fraction $1 - \beta$ at each subsequent encounter. The response to backward incidence is the forward response of the mirrored profile at the corresponding field angle. For the larger positive slants and deeper etches studied here, backward light attenuates rapidly over successive encounters. Even appreciable forward-to-backward conversion can then yield little return. Following a single sequence reduces the evaluation cost. Section 5 compares designs optimized with the two models.

The symmetric model provides an ideal reference for one-way propagation. In a passive reciprocal grating without polarization conversion, initial in-coupling is reciprocal to out-coupling from the reverse guided wave into the corresponding air-side direction, giving $\beta \geq \alpha$ [3–5]. At $\beta = \alpha$, forward guided light either continues by zeroth-order reflection or couples out by $-1$-order transmission. The two reflected orders responsible for rear-surface leakage and backward conversion can propagate on all three platforms. When these channels carry appreciable power, setting $\beta = \alpha$ underestimates forward loss. Goodsell et al. used similar complementary coefficients [12]. Section 3.2 compares the models for representative profiles.

We retain the diffraction orders that carry power. These are $0$ and $\pm 1$ for external incidence, $0$, $-1$, and $-2$ for forward guided incidence, and $0$, $+1$, and $+2$ for backward guided incidence. For external incidence, the normalized in-plane wavevector magnitudes of the $\pm 1$ orders lie within the TIR window $(1, n)$ throughout the field of view. The corresponding minimum for the $\pm 2$ orders is approximately 2.61, above the substrate index $n = 2.0$, so these orders are evanescent. They are retained in the RCWA solution. At each field angle, we add the contributions from different pupil points incoherently in power.

For a given profile, field angle, and polarization, $G_{\mathrm{F}}$ (equal to $\alpha$) and $G_{\mathrm{B}}$ give the initial in-coupling efficiencies into the forward and backward channels. The fractions of incident forward guided power that continue in the same channel and convert to the backward channel are $T_{\mathrm{FF}} = 1 - \beta$ and $T_{\mathrm{FB}}$. The corresponding fractions for backward guided incidence are $T_{\mathrm{BB}}$ and $T_{\mathrm{BF}}$. In unetched zones, $T_{\mathrm{FF}} = T_{\mathrm{BB}} = 1$ and the other coefficients are zero. If the first encounter lies outside the grating, $G_{\mathrm{F}} = G_{\mathrm{B}} = 0$.

We use the full model for optimization and report its results, use the one-way model for numerical comparison, and retain the symmetric model as an ideal reference.

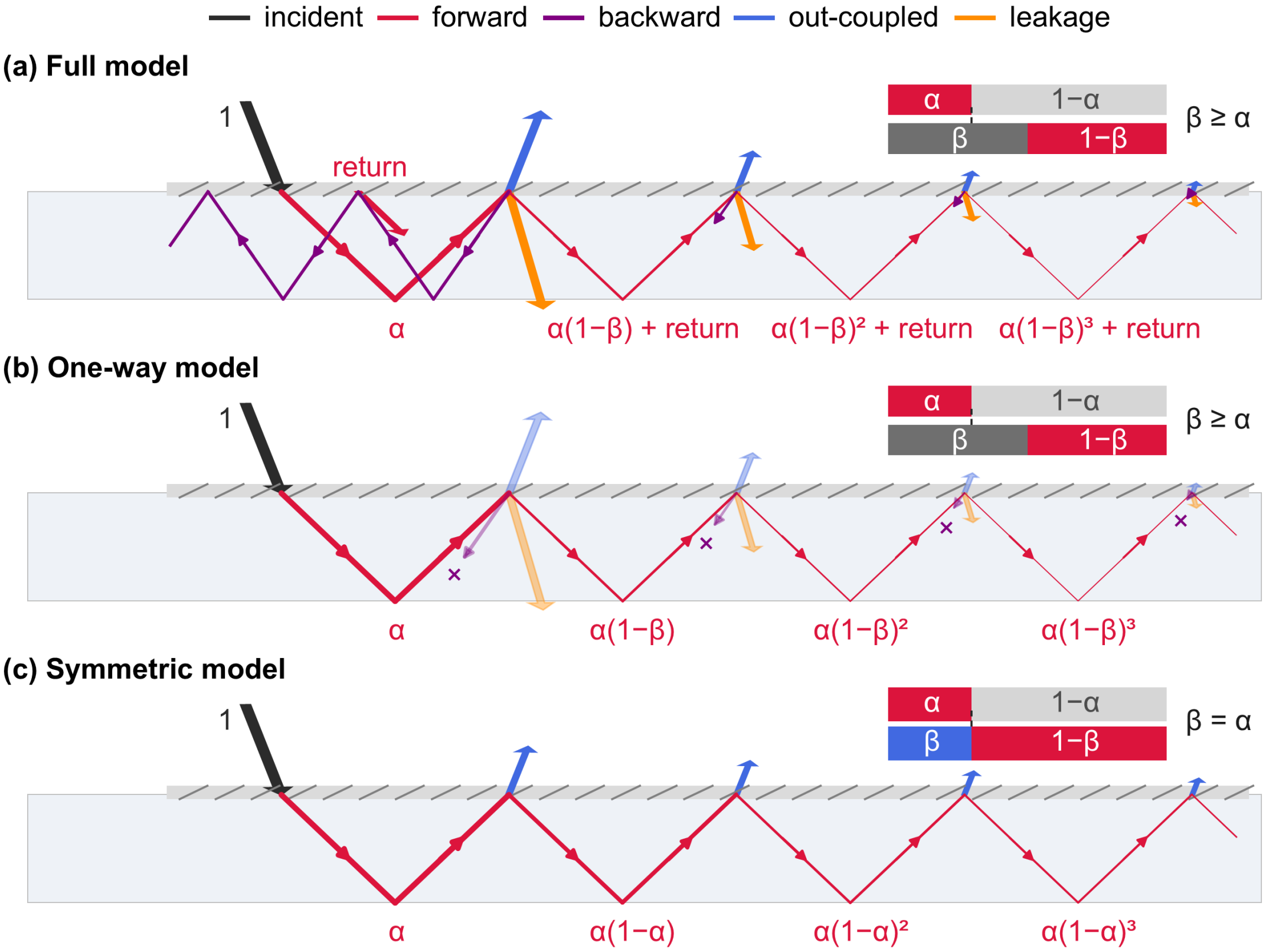

**Fig. 2.** The three propagation models. Black denotes external incident light, red forward guided light, purple backward guided light, blue out-coupling into air, and orange rear-surface leakage. The expressions beside the paths give the power in each segment in terms of $\alpha$ and $\beta$. The example uses $\alpha = 0.3$. The full and one-way models use $\beta = 0.5$, and the symmetric model uses $\beta = \alpha$. (a) The full model includes both forward-to-backward conversion and return from the backward to the forward channel. The term $\mathrm{return}$ denotes the contribution to the forward power in that segment from light converted back into the forward channel. (b) The one-way model drops backward power from the propagation calculation and counts forward-to-backward conversion as loss. (c) The symmetric model sets $\beta = \alpha$ and retains same-channel continuation and the out-coupling channel into air that is reciprocal to initial in-coupling. The bars at the upper right show $\alpha$ and $\beta$, respectively.

### 3.2. Bidirectional Propagation and Numerical Comparison

To link successive diffraction events, we index the interaction positions by the accumulated propagation steps. For one pupil sample, let $\boldsymbol{p}_0$ be the location of the first encounter, and let $\boldsymbol{d}_{\mathrm{F}}$ and $\boldsymbol{d}_{\mathrm{B}}$ be the forward and backward displacements between successive encounters. After $i$ forward steps and $j$ backward steps, the position of state $(i, j)$ is

$$\boldsymbol{p}(i, j) = \boldsymbol{p}_0 + i\boldsymbol{d}_{\mathrm{F}} + j\boldsymbol{d}_{\mathrm{B}}, \tag{6}$$

Let $F(i,j)$ and $B(i,j)$ denote the two powers arriving at state $(i,j)$. Forward continuation and conversion from backward to forward both feed state $(i+1,j)$. Backward continuation and conversion from forward to backward both feed state $(i,j+1)$. Denote the corresponding increments by $\Delta F_{(i,j)\to(i+1,j)}$ and $\Delta B_{(i,j)\to(i,j+1)}$. The coefficients come from the response table for the zone containing $\boldsymbol{p}(i,j)$ (Fig. 3(a)).

$$
\begin{aligned}
\Delta F_{(i,j)\to(i+1,j)} &= T_{\mathrm{FF}}F(i,j) + T_{\mathrm{BF}}B(i,j),\\
\Delta B_{(i,j)\to(i,j+1)} &= T_{\mathrm{FB}}F(i,j) + T_{\mathrm{BB}}B(i,j).
\end{aligned} \tag{7}
$$

We start by normalizing the external incident power at $\boldsymbol{p}_0$ to unity and setting $F(1,0) = G_{\mathrm{F}}$ and $B(0,1) = G_{\mathrm{B}}$. All other states start at zero. At each state, we sum the incoming contributions separately for the two guided channels. Every propagation step increases $i+j$ by one, so the states form a directed acyclic graph and can be evaluated in increasing order of $i+j$ (Fig. 3(b)).

At $\theta_y = 0$, the displacements are collinear, and there can be infinitely many back-and-forth states within the grating. The calculation is truncated at a maximum number of propagation steps (Section 3.3). At $\theta_y \neq 0$, the displacements are noncollinear and the finite grating contains only a finite number of states (Fig. 3(c)). Only forward guided power leaving the grating region is counted toward the target output. We average the outputs for the two polarizations and then take the pupil area average to obtain $\eta(\boldsymbol{\theta})$ at each field angle and compute the full-field $\mathrm{HM}$.

For a given geometry, field angle, and pupil sample, we precompute which states lie inside the grating, their zones, and their evaluation order. All candidates at the same geometry reuse this information. Each evaluation looks up the coefficients of the selected profile at each state once, so its cost grows linearly with the number of states. When the displacements are noncollinear, halving the substrate thickness halves both step lengths and roughly quadruples the number of grating states. Field angles and candidate designs can be evaluated in parallel.

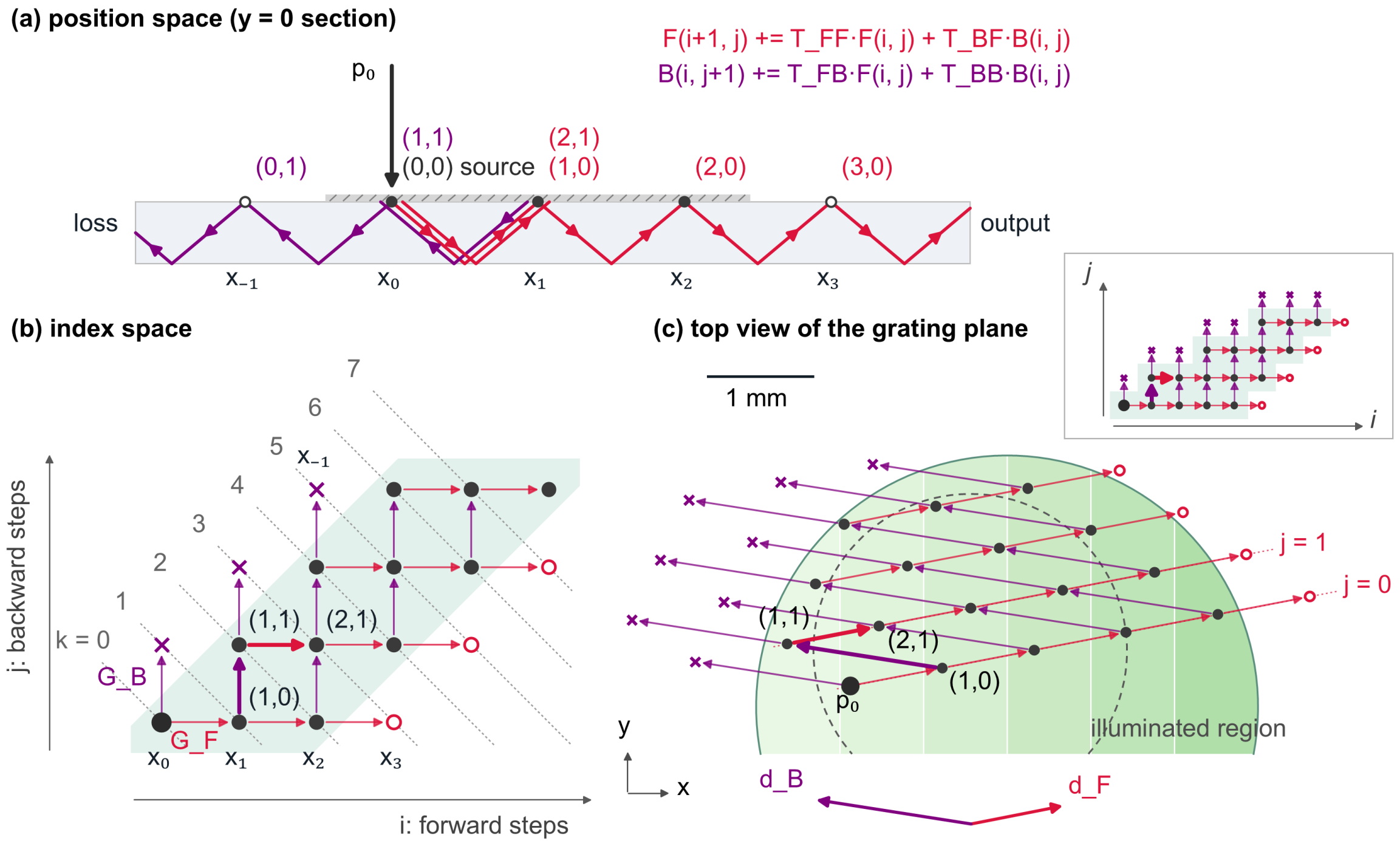

**Fig. 3.** State recursion for bidirectional propagation. Red denotes forward guided light and purple denotes backward guided light. (a) Example path at $\theta_x = \theta_y = 0$. Different cumulative step counts can correspond to the same position. The illustrated path passes through $(1,0)$, $(1,1)$, and $(2,1)$ in sequence. (b) Corresponding state lattice. Forward and backward propagation increment $i$ and $j$, respectively. Dashed lines indicate the processing order $i+j=k$. Red circles mark forward output states, and purple

crosses mark states where backward light exits the grating. The states inside the grating form an infinite diagonal strip, and the number of steps is truncated in the calculation. (c) Top view for P2 at $\theta_x = -10°$, $\theta_y = 15°$, $h = 2\,\mathrm{mm}$, and $R = R_{\mathrm{c}}$. The displacements are noncollinear, and the illustrated path returns to a different forward propagation sequence. The upper-right inset shows the corresponding finite set of states. The dashed circle marks the illuminated region. The displacement vectors and the grating geometry are drawn to the same scale.

We test the three propagation models in Fig. 4 against our in-house system-level ray tracing. The three uniform-grating cases share the P1 geometry ($h = 2\,\mathrm{mm}$, $R = R_{\mathrm{c}} = 2.40\,\mathrm{mm}$) and an exit pupil sampling interval of 0.05 mm. Only the ridge profiles vary. At each grating encounter, the solver uses RCWA to compute the complex amplitudes of the propagating diffraction orders and retains polarization conversion. The solver is described in Supplement 1, Sec. S1. In all three cases, the full model and ray tracing differ by no more than 0.001 in $\mathrm{HM}$.

For the grating with vertical ridges, the in-coupling efficiencies of the $+1$ and $-1$ orders are similar. At each encounter, about 12% of the forward power converts to the backward channel, and some of that power returns to the forward output. The one-way and symmetric models underestimate $\mathrm{HM}$ by about 27% and 16%, respectively. For the moderately slanted profile, about 43% of the forward guided power converts to the backward channel at each encounter, but little returns to the forward output. The one-way result is only about 2% lower, while the symmetric model omits additional losses and overestimates $\mathrm{HM}$ by about 35%. For the steeply slanted profile, about 6% of the forward guided power converts to the backward channel, and the symmetric result is about 5% higher. Slant angle alone is insufficient to establish whether either reduction is valid. Etch depth, duty cycle, and angular response also matter.

Section 5 compares the models for the optimized designs, and Table S1 (Supplement 1, Sec. S2) gives the efficiency differences between the symmetric and full models.

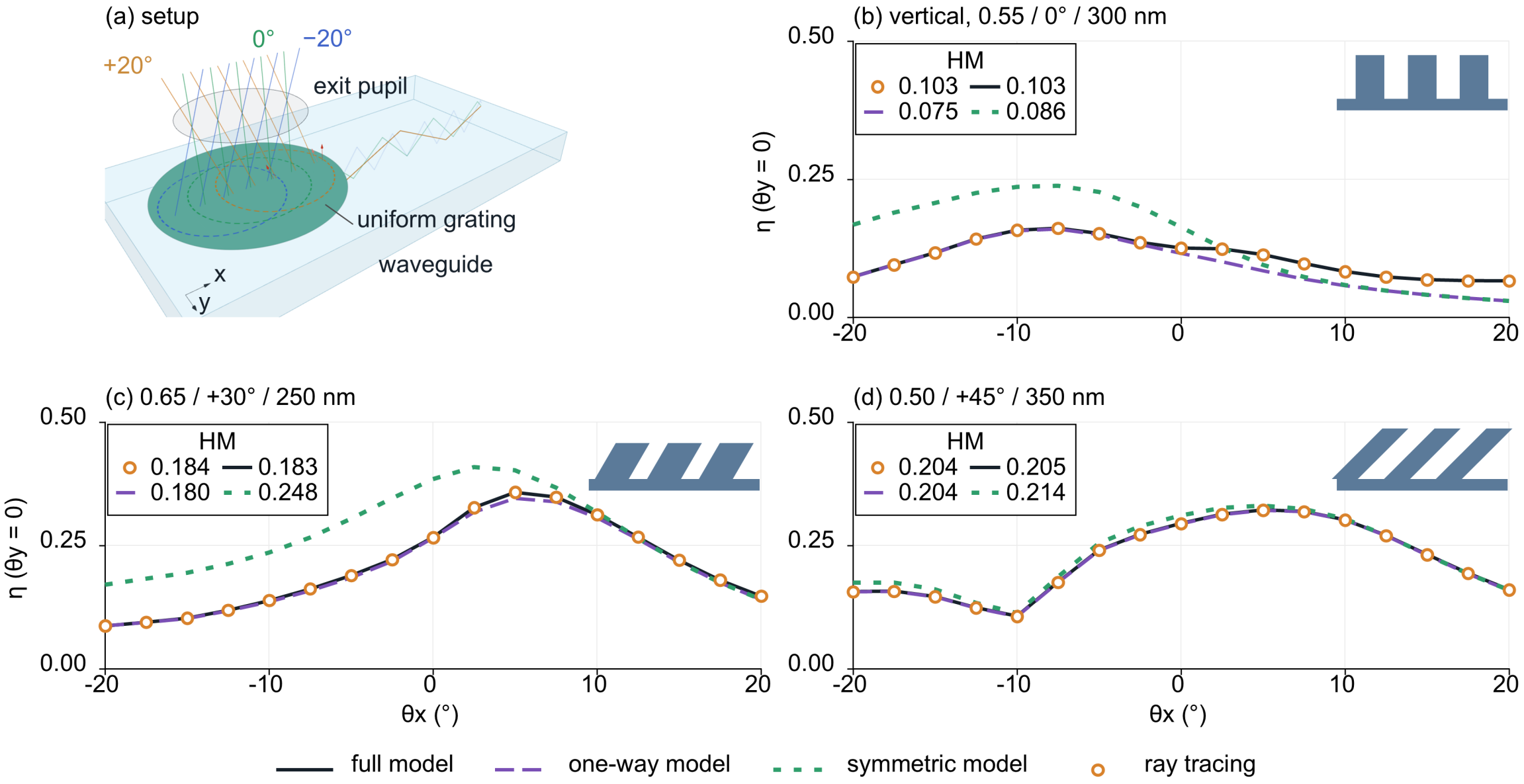

**Fig. 4.** Comparison of the three propagation models with system-level ray tracing. (a) P1 geometry with $h = 2\,\mathrm{mm}$ and $R = R_{\mathrm{c}} = 2.40\,\mathrm{mm}$, using a uniform grating. (b)–(d) Net in-coupling efficiency for unpolarized input as a function of $\theta_x$ at $\theta_y = 0$. The duty cycle, slant angle, and etch depth are (b) 0.55, $0°$, and 300 nm, (c) 0.65, $+30°$, and 250 nm, and (d) 0.50, $+45°$, and 350 nm. The black solid, purple dashed, and green dotted curves correspond to the full, one-way, and symmetric models, respectively. Open circles show system-level ray-tracing results. All calculations use an exit pupil sampling interval of 0.05 mm. The annotated $\mathrm{HM}$ values are computed over the full field of view. The upper-right insets show the grating cross-sections.

### 3.3. Zone-by-Zone Optimization

For the zone layout in Section 2, we vary the exit pupil distance $h$, the relative radius $R/R_{\mathrm{c}}$, and the profiles of the six zones. Each zone can use a single-layer slanted profile allowed by the fabrication constraints or remain unetched. Changing a profile affects both initial in-coupling in that zone and the continuation of light already guided through it. We therefore evaluate each update using the net in-coupling efficiency of the entire grating.

We calculate the local diffraction response of each candidate profile by RCWA. The method uses the spatial periodicity of the grating to expand the electromagnetic fields into coupled spatial harmonics. Matching the fields at the interfaces gives the reflected and transmitted amplitudes of the diffraction orders [23]. At $\theta_y = 0$, the transverse electric (TE) polarization has its electric field parallel to the grooves ($y$ direction), and the transverse magnetic (TM) polarization has its electric field in the $xz$ plane of incidence. For one-dimensional binary gratings, Moharam et al. developed stable formulations for TE and TM polarization and for conical incidence. They also examined how the number of harmonics affects convergence of the diffraction efficiencies [24]. For layered surface-relief gratings, the enhanced transmittance matrix approach improves the numerical stability of field matching between layers in the presence of evanescent fields [25].

We obtain the diffraction efficiency of each propagating order by dividing its normal power flux by the incident normal power flux. For each candidate profile, field angle, and polarization, we calculate the six power coefficients in Section 3.1 and check them against energy conservation and mirror duality. Each set of fabrication constraints uses one response table for all $(h, R)$. P1 and P2 share the baseline table. Let $N$ denote the truncation order of the RCWA expansion in spatial harmonics. For optimization and the reported design efficiencies, we use $N = 5$ and evaluate 119 field angles at $2.5°$ intervals.

The continuation coefficients multiply along a sequence, so averaging the local $\alpha$ and $\beta$ before propagation gives a different result from the output averaging described in Section 3.1. Even an isotropic grating can convert polarization under conical incidence [26]. The scalar recursion uses the co-polarized zeroth-order reflection for continuation and treats power converted to the other polarization as loss. Section 5 checks the chain calculation against system-level ray tracing that retains polarization conversion.

For each platform, we use two-stage coordinate descent to optimize the zones at 187 geometry points over $h \in [0,8]\,\mathrm{mm}$ and $R/R_{\mathrm{c}} \in [0.6,1.4]$ [27]. Starting from uniform gratings and random designs, the coarse search uses a 0.3 mm exit pupil sampling interval and screens the full response table for each zone. The fine search uses a 0.15 mm interval to refine the design within the retained candidate sets; at truncation, the remaining guided power is at most $1.1 \times 10^{-5}$. The highest $\mathrm{HM}$ found at each point is used to compare geometries across the sweep.

To account for the weakest field, we start from the highest-$\mathrm{HM}$ design at each geometry and maximize $\mathrm{HM} + \mu\,\mathrm{MFE}$ for nine weights $\mu$ between 0.05 and 5. We extract nondominated designs at each geometry, pool them, and apply a second nondominance filter to obtain the Pareto front across geometries. For each point in the design maps, we report the design with the highest $\mathrm{MFE}$ among those within 0.003 of that point's maximum $\mathrm{HM}$.

We run the optimization separately with the full and one-way models. The one-way model follows a single forward sequence and reduces the state lattice from two dimensions to one. We keep the geometry and zone profiles of the selected one-way designs fixed and reevaluate them with the full model so they can be compared with designs optimized using the full model.

The response table also describes the local responses available under each set of fabrication constraints. At each field angle, we take the highest initial in-coupling efficiency $\alpha$ among the candidate profiles and then average these maxima over the field. We do this separately for unpolarized input and for each of the two linear polarizations. The profile that gives the maximum can vary with field angle.

For an individual profile, we find the peak, peak angle, and full width at half maximum (FWHM) of the unpolarized $\alpha(\theta_x)$ at $\theta_y = 0$. We interpolate linearly to locate the half-maximum points and clip the interval at the $\pm 20°$ field boundaries. For profiles with a peak of at least 0.5, we compare the FWHM and the loss-to-in-coupling ratio $\rho = \beta/\alpha$ at the peak angle. In this plane, where the grating does not convert polarization, $\rho = 1$ corresponds to the reciprocity lower bound on loss. We also compare the highest peak attainable at a prescribed FWHM threshold. These statistics help explain the effect of relaxing the fabrication constraints. The zone optimization uses the actual responses of the candidate profiles. Table S2 (Supplement 1, Sec. S3) summarizes the statistics.

### 3.4. Geometric Efficiency Bounds

For a fixed field angle $\boldsymbol{\theta}$, let $A_p$ be the exit pupil area, $G$ the input grating region, and $S$ the intersection of $G$ and the illuminated region at that angle. Under uniform illumination, $f_{\mathrm{IG}}(\boldsymbol{\theta}) = \mathrm{area}(S)/A_p$ is the fraction of incident power intercepted by the grating. The forward exit window consists of the positions in $G$ from which the next step along $\boldsymbol{d}_{\mathrm{F}}$ leaves $G$. Its area $A_W(\boldsymbol{\theta})$ for a circular grating is the disk area minus its overlap with a copy displaced by $\boldsymbol{d}_{\mathrm{F}}$. For passive reciprocal gratings under uniform unpolarized illumination, the full model satisfies

$$\eta(\boldsymbol{\theta}) \leq \min\left\{ f_{\mathrm{IG}}(\boldsymbol{\theta}), \frac{A_W(\boldsymbol{\theta})}{A_p} \right\}. \tag{8}$$

For the circular grating and pupil considered here, the one-way model and the full model in the $\theta_y = 0$ plane also satisfy

$$\eta(\boldsymbol{\theta}) \leq C(\boldsymbol{\theta}), \qquad C(\boldsymbol{\theta}) = \frac{\mathrm{area}\{\boldsymbol{p} \in S : \boldsymbol{p} + \boldsymbol{d}_{\mathrm{F}} \notin S\}}{A_p}. \tag{9}$$

The numerator of Eq. (9) is the area of the positions in $S$ whose next forward interaction lies outside $S$, that is, the last illuminated area element of each illuminated forward sequence. Equivalently, consider parallel chords of $S$ along the forward displacement. For a chord of length $L_S$, the counted length is $\min(L_S, \|\boldsymbol{d}_{\mathrm{F}}\|)$. Integrating these lengths gives the fieldwise limit in panel (d) of Figs. 5–7. The derivations of the two bounds, the local reciprocity inequality, and mirror duality are given in Supplement 1, Sec. S4.

At fixed wavelength, grating period, and substrate refractive index, the classical geometric limit depends on substrate thickness, exit pupil geometry, field of view, and grating coverage. It can be evaluated without recalculating individual grating profiles and provides a reference for estimating the remaining scope for improvement. Equation (9) bounds the one-way model and the full model at $\theta_y = 0$. The exit-window bound in Eq. (8) applies to general two-dimensional bidirectional propagation.

## 4. Results for the Three Platforms

We use the classical geometric limit defined in Section 3.4 as a common geometric benchmark across the three platforms. The optimized designs have net in-coupling efficiencies below this limit at every field angle. Section 5 compares the full and one-way models to assess the effect of backward return on these designs. The dashed curves in panel (d) of Figs. 5–7 show the fieldwise classical limit at $\theta_y = 0$. The limit is lower at negative horizontal field angles because the forward propagation step is shorter. A thinner substrate also shortens the distance between successive encounters, lowering the limit for P2 relative to P1 and P3.

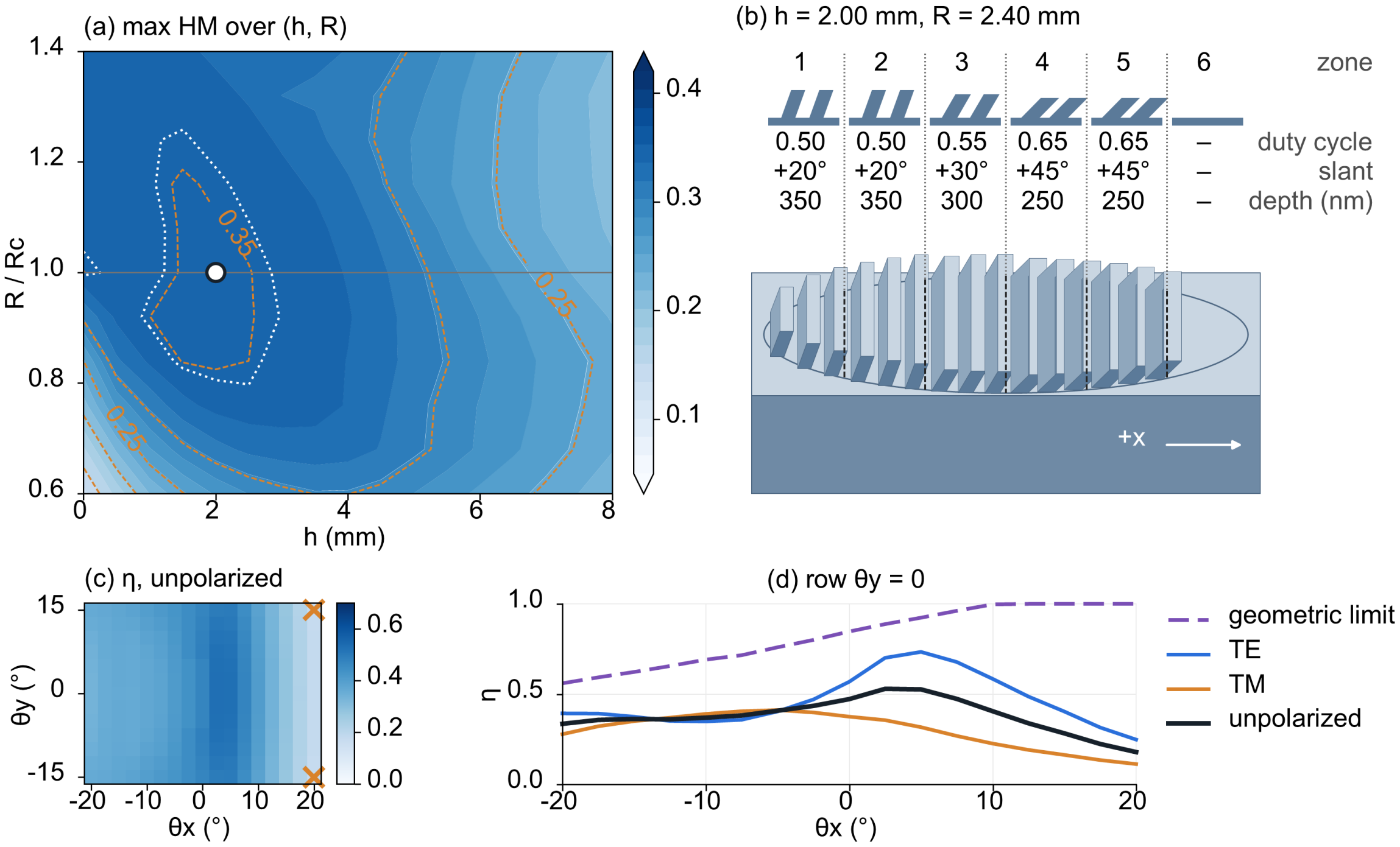

**Fig. 5.** Optimization results for P1 (1 mm, baseline fabrication constraints). (a) $\mathrm{HM}$ as a function of $h$ and $R/R_{\mathrm{c}}$. The blue shading shows the full-model results, and the orange dashed curves are $\mathrm{HM}$ contours for the one-way model. The white dot marks the best design found in the sweep. The white dotted line encloses the region where $\mathrm{HM}$ is within 0.005 of the maximum. (b) Zone profiles and overall schematic of the best design. The upper row lists the duty cycle, slant angle, and etch depth. Dashed lines mark zone boundaries. The cross-sections are drawn to scale, while the overall schematic exaggerates the period and height. (c) Net in-coupling efficiency for unpolarized input across the full field of view. Orange crosses mark the field angles with the lowest efficiency. (d) Efficiencies for TE, TM, and unpolarized input at $\theta_y = 0$. The dashed line is the fieldwise classical geometric limit $C(\boldsymbol{\theta})$ calculated from Eq. (9).

## 4.1. P1: Baseline Platform

The highest $\mathrm{HM}$ found for P1 is 0.352 at $h = 2\,\mathrm{mm}$ and $R = R_{\mathrm{c}}$, reaching 44% of the classical geometric limit (Eq. (9) and Fig. 5(a)). For the 1 mm substrate, the limit is 0.800 at $R \geq R_{\mathrm{c}}$. In the radius sweep, at $R < R_{\mathrm{c}}$ the grating clips the illuminated regions for some field angles, reducing the incident power available for in-coupling. With the radius optimized separately at each distance, the optimized efficiencies at sampled values of $h$ from 0 to 2.5 mm are close to the maximum, except at $h = 0.5\,\mathrm{mm}$. We define the saturation radius as the smallest sampled $R$ for which $\mathrm{HM}$ lies within 0.005 of the maximum at that $h$. For P1, it is approximately $0.84R_{\mathrm{c}}$ at sampled values of $h$ from 1.5 to 2.5 mm and $0.76R_{\mathrm{c}}$ at the sampled distances $h \geq 3\,\mathrm{mm}$.

The slant increases along $x$ in the best design, and the farthest downstream zone remains unetched. At the positive horizontal field edge, efficiency falls below its value near the field center even though the classical geometric limit is high (Fig. 5(b)–(d)). The classical geometric limit alone does not explain this decrease. The angular responses of the zone profiles and the losses at subsequent encounters must also be considered. In the same geometry, the best uniform grating reaches an $\mathrm{HM}$ of 0.227, below that of the zoned design.

## 4.2. P2: Substrate Thickness Reduced to 0.5 mm

With full coverage, the $\mathrm{HM}$ of the classical geometric limit for P2 is 0.453. The highest $\mathrm{HM}$ in the sweep is 0.262 at $h = 0$ and $R = R_{\mathrm{c}}$. The efficiency optimized at each distance decreases as $h$ increases (Fig. 6). Related geometric analyses are given in Refs. [3,4,11].

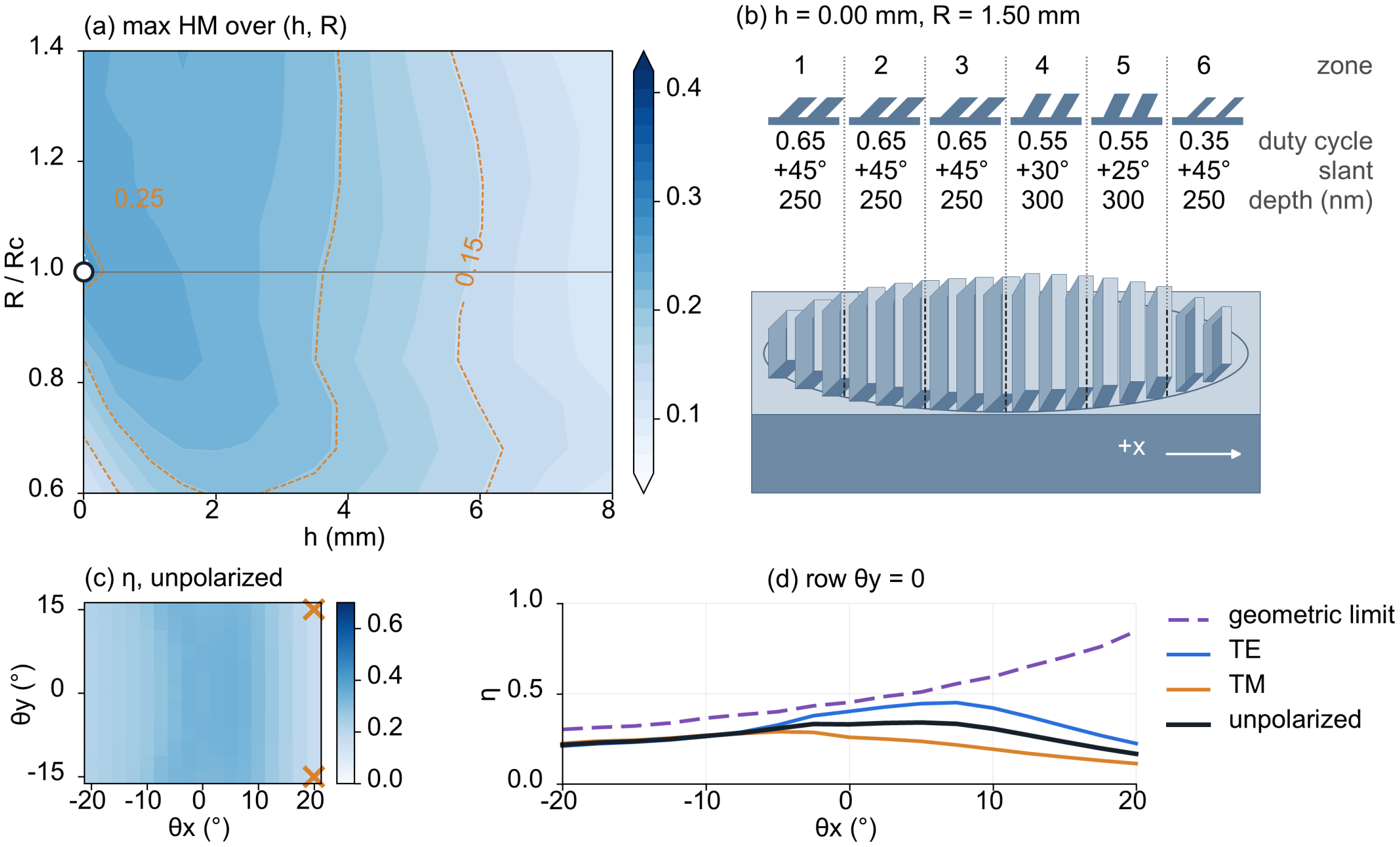

**Fig. 6.** Optimization results for P2 (0.5 mm, baseline fabrication constraints). (a) $\mathrm{HM}$ as a function of $h$ and $R/R_{\mathrm{c}}$. The blue shading shows the full-model results, and the orange dashed curves are $\mathrm{HM}$ contours for the one-way model. The white dot marks the best geometry found in the sweep. (b) Zone profiles and overall schematic of the best design. The upper row lists the duty cycle, slant angle, and etch depth. Dashed lines mark zone boundaries. The cross-sections are drawn to scale, while the overall schematic exaggerates the period and height. (c) Net in-coupling efficiency for unpolarized input across the full field of view. Orange crosses mark the field angles with the lowest efficiency. (d) Efficiencies for TE, TM, and unpolarized input at $\theta_y = 0$. The dashed line is the fieldwise classical geometric limit $C(\boldsymbol{\theta})$ calculated from Eq. (9).

The P2 substrate is half as thick as P1, so the forward step is half as long and guided light encounters the grating more often over the same distance. At $h = 0$, the illuminated regions of all fields coincide. As $h$ increases, these regions shift apart, and for some fields the guided wave undergoes more downstream encounters outside its illuminated region. These encounters can remove power from the forward wave without providing fresh in-coupling from that field. This loss favors shorter distances in P2. All six zones are etched in the best P2 design, and the variation in slant angle along $x$ differs from that in P1.

### 4.3. P3: Relaxed Fabrication Constraints

Under the relaxed slant angle and aspect ratio constraints, the highest $\mathrm{HM}$ found for P3 is 0.407 at $h = 3\,\mathrm{mm}$ and $R = 0.84R_{\mathrm{c}}$ (Fig. 7). With the radius optimized separately at each distance, the optimized efficiencies at sampled values of $h$ from 2 to 4 mm are close to the maximum. A near-maximum efficiency is also obtained at $h = 0$. Compared with P1, the high-efficiency region extends to larger exit pupil distances.

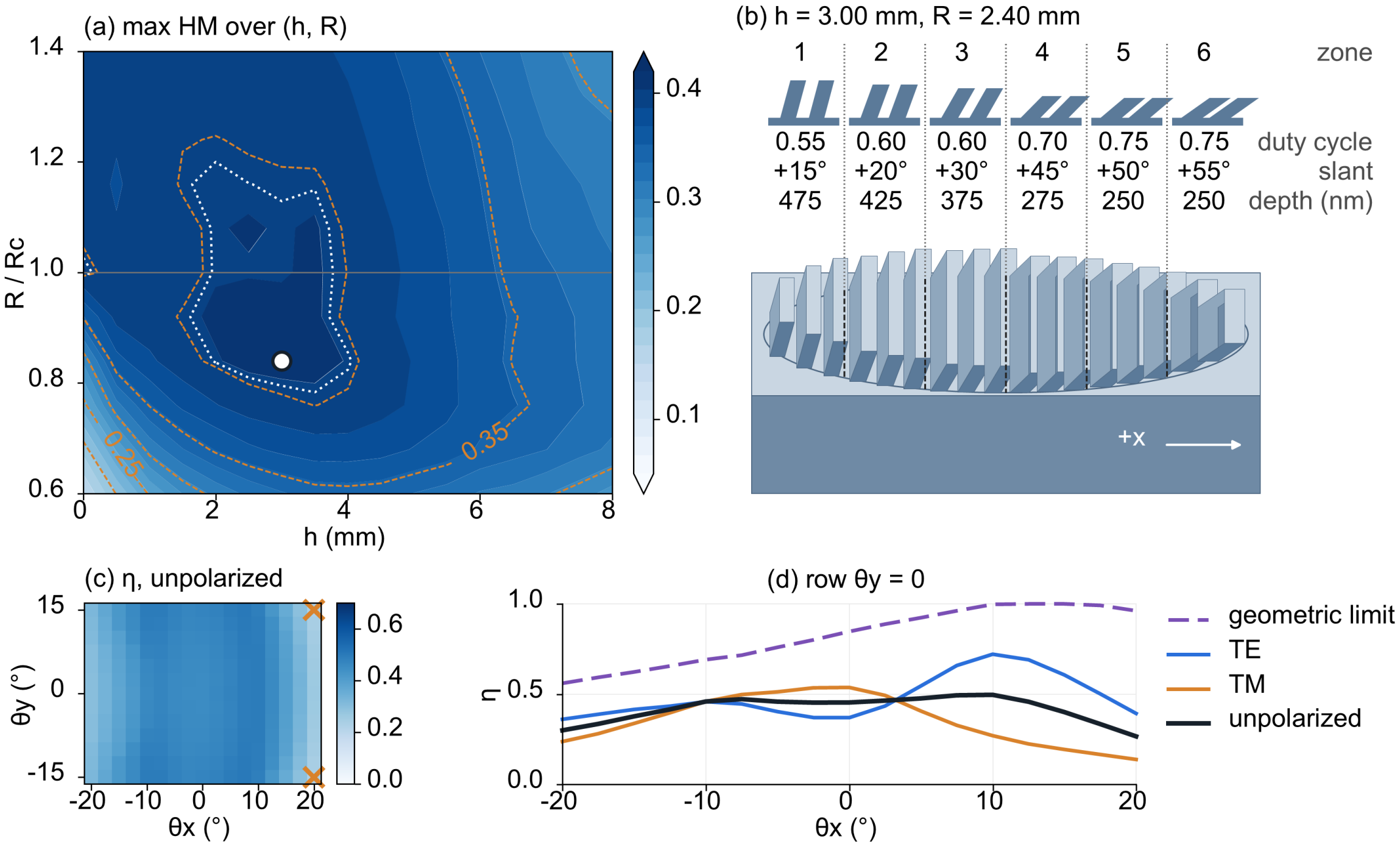

**Fig. 7.** Optimization results for P3 (1 mm, relaxed fabrication constraints). (a) HM as a function of $h$ and $R/R_{\mathrm{c}}$. The blue shading shows the full-model results, and the orange dashed curves are HM contours for the one-way model. The white dot marks the best design found in the sweep. The white dotted line encloses the region where HM is within 0.005 of the maximum. (b) Zone profiles and overall schematic of the best design. The upper row lists the duty cycle, slant angle, and etch depth. Dashed lines mark zone boundaries. The cross-sections are drawn to scale, while the overall schematic exaggerates the period and height. (c) Net in-coupling efficiency for unpolarized input across the full field of view. Orange crosses mark the field angles with the lowest efficiency. (d) Efficiencies for TE, TM, and unpolarized input at $\theta_y = 0$. The dashed line is the fieldwise classical geometric limit $C(\boldsymbol{\theta})$ calculated from Eq. (9).

P3 has the same substrate thickness as P1 and the same classical geometric limit under full coverage. All six zones are etched in the best P3 design. The slant increases along the propagation direction, and the deeper profiles lie upstream (Fig. 7(b)). The relaxed fabrication constraints admit profiles with higher peaks that retain narrow angular responses (Table S2). As the illuminated regions separate with increasing $h$, different zones can match different fields with these profiles. This accounts for the extension of the high-efficiency region toward larger $h$ in Fig. 7(a).

### 4.4. Comparison of the Three Platforms

The choice of grating radius and exit pupil distance follows consistent rules across the three platforms. The classical geometric limit depends only on the substrate thickness, exit pupil, and field of view and no longer changes for $R \geq R_{\mathrm{c}}$. The optimized efficiency can saturate before the grating reaches the full-coverage radius. At $h = 0$, it saturates at a relative radius $R/R_{\mathrm{c}}$ of about 0.9–1.0. At larger exit pupil distances, saturation occurs at 0.6–0.84. The exit pupil distance involves a trade-off between two effects. Increasing $h$ separates the illuminated regions of different fields, so that different zones can serve different fields, but it also lengthens the loss-only segments. The benefit of the former depends on the angular bandwidth of the profiles, and the cost of the latter grows as the substrate becomes thinner, which explains why the optimal exit pupil distances of P2 and P3 are 0 and 3 mm, respectively (Sections 4.2 and 4.3). The advantage of zoned designs over the best uniform grating also grows with $h$, from 4%–8% at $h = 0$ to a factor of 2.0–2.5 at $h = 8\,\mathrm{mm}$.

Substrate thickness and fabrication affect the efficiency in different ways. Thinning the substrate to 0.5 mm lowers the classical geometric limit from 0.800 to 0.453 and the highest HM from 0.352 to 0.262, yet the best design reaches 58% of its own limit, so the efficiency is limited first by geometry. The limit of the 1 mm substrate is much higher, and P1 and P3 reach only 44% and 51% of it, so the main limitation becomes the grating response. Of the gap between the best design of each platform and its limit, the shape of the angular response accounts for 64%–77%, the difference in in-coupling between the two polarizations for 17%–29%, and the additional guided-wave loss above the reciprocity lower bound for only 4%–7% (Table S1; the decomposition is described in Supplement 1, Sec. S2). Relaxing the fabrication constraints raises the highest HM by 15%, with larger gains at larger exit pupil distances, and the reason again lies in the angular response. Among profiles with an FWHM of $15°$ or less, the highest peak in-coupling efficiency rises from 0.13 to 0.73, and narrow-band, high-efficiency profiles allow each zone to serve a narrower range of fields (Table S2). Further gains on thick substrates should therefore come first from improving the angular response of each zone over the fields it serves; the polarization difference term could be reduced with polarization-balanced structures [21].

## 5. Validation by System-Level Ray Tracing

To assess prediction error, we evaluate the same set of designs with the chain model and with our in-house system-level ray tracing. For these paired evaluations, both calculations use RCWA harmonic truncation $N = 5$ and deterministic exit pupil sampling at 0.05 mm intervals (see Supplement 1, Sec. S5). Across 1,685 matched designs, the maximum and median relative deviations in full-field harmonic-mean efficiency were 0.99% and 0.08%, respectively. The maximum absolute deviation was 0.0025.

To compare the two optimization workflows, we fix the geometry on each platform and optimize the six zone profiles for HM and MFE. We use $h = 2\,\mathrm{mm}$ and $R = 2.40\,\mathrm{mm}$ for P1, $h = 0.05\,\mathrm{mm}$ and $R = 1.52\,\mathrm{mm}$ for P2, and $h = 3\,\mathrm{mm}$ and $R = 2.40\,\mathrm{mm}$ for P3. The fixed P2 comparison geometry differs from the sweep maximum at $h = 0$ in Section 4.2. The ray-tracing setup requires a finite separation between the exit pupil and grating, so the P2 validation uses $h = 0.05\,\mathrm{mm}$. The chain model gives an HM of 0.258 at this geometry, slightly below the 0.262 obtained at the best sampled geometry with $h = 0$. The chain-based workflow uses the response table and coordinate descent in Section 3.3. We then reevaluate the designs on its Pareto front by system-level ray tracing with an exit pupil sampling interval of 0.05 mm. Direct ray-tracing optimization uses the nondominated sorting genetic algorithm II (NSGA-II) [28] to search continuous profile parameters and discrete etching switches, with surrogate-assisted prescreening [29] and initialization with a Sobol low-discrepancy sequence [30]. Supplement 1, Sec. S5 gives the profile sampling, convergence checks, and settings for both workflows.

Under matched geometries and ray-tracing reevaluation conditions, the two workflows give similar Pareto fronts at each platform. The absolute difference in the highest HM is at most 0.006 (Fig. 8). At the high-MFE end, the chain workflow reaches 0.233 on P1 and 0.254 on P3, compared with 0.220 and 0.245 for direct ray-tracing optimization. On P2, the corresponding values are 0.185 and 0.187. The designs from both workflows also show similar trends in the zone profiles on P1 and P3.

We use the same optimizer with the full and one-way models. The resulting Pareto fronts nearly coincide after reevaluation by system-level ray tracing (purple dashed curves in Fig. 8). On each platform, the two models yield peak HM values that differ by at most 0.0002 after ray-tracing reevaluation. This agreement indicates that backward-to-forward conversion contributes little to the forward output in the slanted-grating designs compared here (slant angles of $15°$–$55°$). The symmetric model, in contrast, is systematically optimistic: for the highest-HM design on each platform, using the symmetric response raises HM by 0.014–0.027 (Table S1), and for the best P1 design (Fig. 5(b), 0.05 mm pupil sampling), system-level ray tracing and the full, one-way, and symmetric models give HM values of 0.3535, 0.3537, 0.3530, and 0.3733, respectively. By reducing the state lattice from two dimensions to one, the one-way model speeds up single-core evaluation of a design by factors of 4.4, 8.1, and 4.2 on P1, P2, and P3, respectively, at 0.15 mm pupil sampling. It speeds up the full optimization runs by factors of 3.4, 6.8, and 4.0 (Table 2). P2 has the thinnest substrate and the most bidirectional states, so it shows the largest speedup.

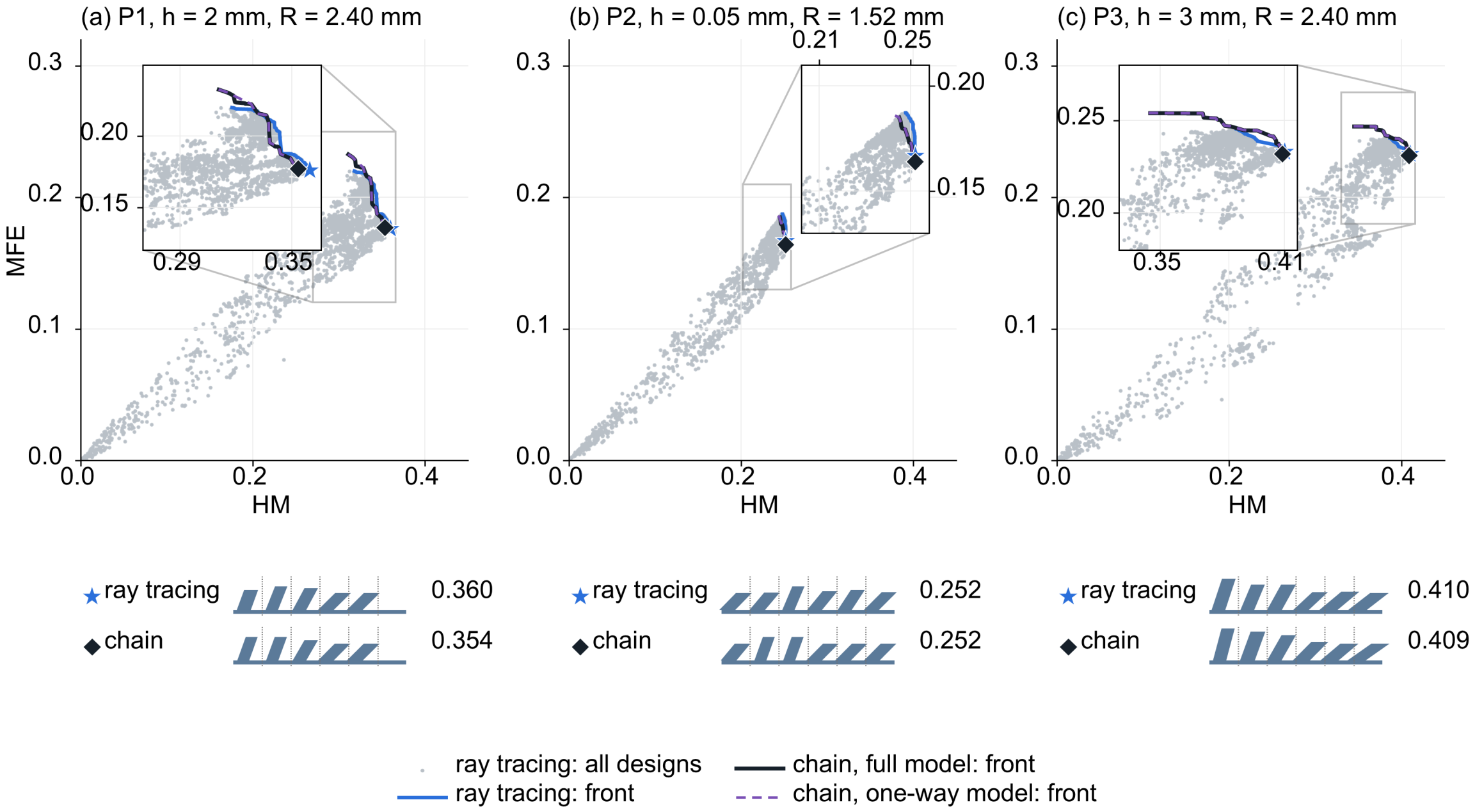

**Fig. 8.** Multiobjective optimization results in $\mathrm{HM}$ and $\mathrm{MFE}$ for the three platforms. Gray points show the candidates from direct system-level ray-tracing optimization, and the blue curve shows its Pareto front. The black curve and purple dashed curve show the fronts obtained with the full and one-way models, respectively, after reevaluation by system-level ray tracing. Blue stars and black diamonds mark the designs with the highest $\mathrm{HM}$ in the two workflows. The lower row shows the corresponding grating profiles by zone, and the values at the right are the reevaluated $\mathrm{HM}$. Insets enlarge the regions with high $\mathrm{HM}$.

Table 2 compares optimization costs at one fixed geometry per platform. The full chain model took 3.9–10.2 min on one core, and direct ray-tracing optimization used 269–1,019 core-hours. Chain-based optimization evaluated about 50–130 times as many designs as direct ray-tracing optimization. With the response tables in place, optimization with the full model used about $1/6{,}300$ to $1/1{,}700$ of the direct ray-tracing core-hours. Optimization with the one-way model used about $1/43{,}000$ to $1/6{,}900$.

**Table 2.** Number of evaluations and computational cost for the two workflows at the geometries selected in Section 5.

| Workflow | Quantity | P1 | P2 | P3 |
| --- | --- | --- | --- | --- |
| System-level ray-tracing optimization | Designs evaluated | 6,000 | 6,000 | 6,000 |
| | Computing cost (core-hours) | 269 | 1,019 | 290 |
| Chain model (full propagation) | Designs evaluated | 317,000 | 389,000 | 803,000 |
| | Single-core run time (min) | 3.9 | 9.6 | 10.2 |
| Chain model (one-way propagation) | Designs evaluated | 316,000 | 388,000 | 714,000 |
| | Single-core run time (min) | 1.2 | 1.4 | 2.5 |

*Note.* The total core-hours for system-level ray tracing are the sum of the number of cores multiplied by the run time for each calculation. For the chain model, the table gives the measured single-core run time, including geometry preprocessing. The timings exclude the one-time RCWA response table calculation, which costs about 1.3 core-hours for the baseline fabrication constraints and 2.5 core-hours for the relaxed fabrication constraints. All geometries under the same constraints share the table.

## 6. Discussion and Conclusion

The chain model uses only the local response table of the grating and the interaction positions inside the grating, and both are independent of the propagation calculation and the optimization. A change of fabrication process, material, or layer stack requires only a recomputed response table (once per process, 1.3–2.5 core-hours here); a change of grating shape, zoning, substrate thickness, or exit pupil requires only new interaction positions; and a change of wavelength, field of view, or substrate refractive index also requires a recomputed response table. For a new platform, the efficiency bound can first be computed from the geometry; the response table is then built and the geometry grid searched point by point, and a few designs are finally confirmed by system-level ray tracing. Gratings with weak polarization conversion, such as volume holographic gratings, can be used directly with a new table. Polarization volume gratings, which rely on polarization conversion, require the propagation calculation to be extended to coupled polarizations, and two-dimensional gratings require extended propagation states.

The calculations in this work use a single wavelength; for multiple wavelengths, each wavelength can be calculated separately. The propagation calculation counts power converted to the other polarization as loss, which is a conservative approximation for gratings with weak polarization conversion, and the comparison with system-level ray tracing shows that its effect is small. All zones share the same period. The source is treated as unpolarized and incoherent; for polarized sources, polarization management can raise the bound, and laser sources require coherent superposition. In substrates with a higher refractive index, the $\pm 2$ orders of the incident light may become guided, which requires extended propagation states and exit definitions. The profiles take values only on the discrete response table, and the difference from optimization over continuous variables is at most 0.006 (Section 5); continuous refinement around the reported designs is possible when needed.

The chain-based power transfer model proposed here computes the local response of the grating separately from the power transfer of the guided light within the grating. It evaluates the in-coupling efficiency of zoned slanted surface-relief gratings quickly and accurately without system-level ray tracing and thereby enables zone-by-zone optimization. Compared with system-level ray tracing, the relative deviation in efficiency is below 1%, the highest optimized efficiencies differ by at most 0.006, and optimization is more than three orders of magnitude faster. On the three platforms, the baseline platform reaches a highest $\mathrm{HM}$ of 0.352, 44% of the classical geometric limit; thinning the substrate to 0.5 mm lowers it to 0.262, and relaxing the fabrication constraints raises it to 0.407. The gap to the limit comes mainly from the angular response of the grating. The method applies equally to input-grating design with other fabrication processes, grating geometries, and platform parameters.

### Funding

This research received no external funding.

### Disclosures

The authors declare no conflicts of interest.

### Data Availability

The simulation data supporting the results of this study are not publicly available and can be obtained from the corresponding author upon reasonable request.